\documentclass{article}

\usepackage{authblk}
\usepackage[english]{babel}
\usepackage[letterpaper,top=2cm,bottom=2cm,left=3cm,right=3cm,marginparwidth=1.75cm]{geometry}
\usepackage{float}
\usepackage{amsmath}
\usepackage{graphicx}
\usepackage[colorlinks=true, allcolors=blue]{hyperref}

\usepackage{changes}
\definechangesauthor[name={Albert}, color=blue]{AR}

\usepackage{lineno}

\title{Teamfights as a Lens for Exploring Cross-Cultural Differences in League of Legends: An Exploratory Analysis}

\author[1]{Grigor Grigoryan}
\author[2]{Cesar O. Diaz}
\author[3]{Albert Sanchez-Niubo}
\author[1]{Jordi Sanchez-Riera}
\affil[1]{Institut de Robotica i Informatica Industrial (IRI), CSIC-UPC}
\affil[2]{Omashu S. L.}
\affil[3]{Department of Social Psychology and Quantitative Psychology, University of Barcelona.}

\begin{document}
\maketitle

\begin{abstract}
\noindent\textbf{Aims.} This study quantifies and compares teamfight engagement behaviour across professional \textit{League of Legends} competitive ecosystems, asking whether regional, demographic, and cultural factors are reflected in observable gameplay.


\noindent\textbf{Methods and Results.} An automated video-analysis pipeline that detects teamfights and estimates the evolving game state yielded match-level behavioural metrics for 40 professional matches from seven ecosystems (2018-2026), examined through six research questions using non-parametric tests. None reached statistical significance at this sample size. Regional differences in engagement intensity are unresolved rather than excluded: a small-to-medium effect the sample could not support ($\eta^2$ = 0.06, p = 0.246), with a league ranking that did not reproduce the aggression stereotypes attributed to these regions. For the East-West contrast the estimate was essentially zero (0.208 versus 0.209; Hodges-Lehmann difference -0.002, 95\% CI -0.071 to 0.063; p = 1.00), as was the association with roster nationality composition. Team age and roster tenure were unrelated to engagement, and the model's game-state advantage identified the winner in 62.5\% of matches, above chance but not significantly so (p = 0.077). The clearest structure was a monotonic rise in engagement intensity with ecosystem maturity (emerging 0.179 $<$ established 0.244 $<$ international 0.304, p = 0.059).

\noindent\textbf{Conclusions.} We identify several descriptive trends in professional playstyles across esports ecosystems, although these differences are not statistically separable at the current sample size. These findings provide an exploratory mapping of regional and ecosystem-level behavioral patterns and suggest trends that should be further investigated and validated using larger datasets.
\end{abstract}

\noindent\textbf{Highlights}
\begin{itemize}
  \item An automated pipeline detects teamfights and estimates game state directly from match broadcasts.
  \item Engagement intensity rises with ecosystem maturity (emerging $<$ established $<$ international).
  \item No statistical East--West cultural divide in teamfight behaviour is observed.
  \item Team demographics (age, roster tenure, nationality homogeneity) show no link to engagement.
  \item Initial exploratory results with a 40-match sample.
\end{itemize}

\noindent\textbf{Keywords:} esports; League of Legends; teamfights; regional playstyles; cross-cultural analysis; computer vision

\section{Introduction}
\label{sec:introduction}

\textit{League of Legends} has evolved from a popular online game into a global competitive ecosystem involving professional players, coaches, analysts, international leagues, and millions of spectators. Its competitive scene brings together players from different countries, regions, and cultural backgrounds, all operating within the same game rules while potentially approaching competition, cooperation, risk, and strategic decision-making in different ways. This combination of global participation and highly structured competition has made \textit{League of Legends} an increasingly attractive environment for interdisciplinary research in computer science, data analytics, psychology, sports science, economics, and organisational studies \cite{hamari2017esports,reitman2020esports,scholz2019esports}.

Over the last decade, research has examined many correlates of competitive success---from mechanical skill, coordination, and risk-taking to fine-grained in-game statistics such as kills, gold, and objective control---substantially advancing our understanding of individual and team performance.

However, most existing analyses describe performance through either individual statistics or aggregated match-level indicators. While these measures are informative, they do not fully capture the collective moments in which strategic decisions, mechanical execution, spatial positioning, and team coordination converge. In \textit{League of Legends}, these elements become especially visible during \textit{teamfights}: short but highly consequential engagements in which several players from both teams interact simultaneously.

Teamfights are among the most decisive and complex events in a match. A single engagement can determine control of an important objective, reverse an existing advantage, alter the momentum of the game, or create a direct path to victory. Unlike isolated kills or individual performance statistics, teamfights reflect collective behaviour. They reveal whether a team prefers to initiate engagements or avoid them, whether players remain grouped or dispersed, how frequently teams commit to high-risk situations, and how effectively they coordinate under pressure.

Despite their strategic importance, teamfights have received comparatively limited attention as a primary unit of analysis. Existing research has extensively investigated who wins, which player performs better, and which statistical factors are associated with success. Yet considerably less is known about how often teams choose to engage in teamfights and whether these engagement patterns vary across competitive environments. In particular, it remains unclear whether teams and players from different leagues, nationalities, or regions exhibit systematically different levels of teamfight activity.

This question is especially relevant because professional \textit{League of Legends} is organised into geographically and culturally distinct competitive ecosystems. Teams from Europe, China, Korea, Japan, Brazil, and other regions compete under the same formal rules, but they develop within different coaching traditions, competitive structures, communication styles, and strategic cultures. These differences may influence how teams interpret risk, coordinate collective actions, and decide when to engage or disengage. Nevertheless, such potential variation is rarely examined through the direct analysis of teamfight behaviour.

In this work, we address this gap by studying teamfights across professional \textit{League of Legends} matches from different competitive leagues and regional contexts. We define a teamfight as an engagement involving at least three actively participating champions from each team. The methodology used for teamfight detection is described in Subsection~\ref{ssec:teamfight_det}.


We then examine whether teamfight frequency and engagement behaviour differ by competitive league, player nationality, and place of residence, treating teamfights as indicators of broader strategic tendencies such as aggression, risk acceptance, and collective coordination.

By shifting the focus from player-centred statistics to coordinated team engagements, this study offers a complementary perspective on how strategic styles vary across professional environments---of use to coaches and analysts---and on how cultural and regional differences surface in collective decision-making within a shared virtual environment.

\textbf{Research Motivation}

Regional ecosystems such as Korea (LCK), China (LPL), Europe (LEC), Brazil (CBLOL), Japan (LJL), and international tournaments (e.g., Worlds, EMEA Masters) have historically developed distinct strategic identities, often described qualitatively (e.g., ``LPL aggression'' versus ``LCK control''); yet few studies quantitatively compare regional playstyles using behavioural match data.

One important dimension of professional gameplay is \textit{engagement intensity}, defined in this study as the frequency of teamfights relative to overall match duration. Teamfights represent moments of direct conflict between teams and are often decisive in determining competitive outcomes. Regions characterized by aggressive gameplay may exhibit higher engagement intensity, while slower and more macro-oriented regions may demonstrate more selective engagement patterns.

\textbf{Research Questions}

Given a data sample of 40 professional matches across seven leagues, we perform an exploratory study framed around research questions rather than confirmatory hypotheses. Each question is answered descriptively and with effect sizes, and directional expectations from prior literature are noted where relevant.


\begin{itemize}

\item \textbf{RQ1:} Does engagement intensity differ across competitive regions (LCK, LPL, LEC, LJL, CBLOL, EMEA Masters, and Worlds)? Regions traditionally associated with aggressive gameplay (e.g., LPL, certain Western teams at Worlds) might be expected to show higher engagement intensity, and macro-oriented regions lower.

\item \textbf{RQ2:} Are longer matches associated with lower engagement intensity, and does this relationship differ across regions?

\item \textbf{RQ3:} Are teams with younger, less experienced rosters associated with higher engagement intensity, and do older, more experienced teams show more controlled play?

\item \textbf{RQ4:} Do some regions show more consistent gameplay styles than others---for example, lower variability in LCK and greater variability in emerging regions such as LJL and CBLOL?

\item \textbf{RQ5:} Can gameplay behaviour help predict match outcomes---does a greater model-estimated game-state advantage increase the probability of winning?

\item \textbf{RQ6:} Is engagement intensity associated with cultural bloc (East vs.\ West) or with roster nationality composition (homogeneity)?

\end{itemize}

\section{Related Work}

Esports has emerged as an important research domain spanning computer science, sports analytics, psychology, and behavioural science. Unlike traditional sports, esports provides highly granular digital records of player actions, enabling researchers to investigate individual performance, teamwork, strategic decision-making, and competitive dynamics using large-scale datasets \cite{hamari2017esports,reitman2020esports,scholz2019esports}. This has led to a growing literature on the structure and organisation of esports ecosystems \cite{pizzo2018esports}, audience behaviour and spectating experiences \cite{hua2023testing}, and competitive performance.

Within \textit{League of Legends} (LoL), previous studies have primarily focused on player performance evaluation, behavioural prediction, communication patterns, and match outcome prediction. Machine learning techniques have frequently been employed to estimate win probabilities, evaluate player skill, and identify gameplay features associated with successful performance \cite{yang2014identifying,cordova2024predict,drachen2014skill,junior2023league}. These studies demonstrate the usefulness of behavioural gameplay data for understanding competitive performance, but they generally emphasise in-game statistics rather than broader demographic or regional characteristics.

A growing body of research has also examined cultural influences within esports and competitive gaming. Cultural values have long been associated with differences in sporting success and competitive behaviour across nations \cite{sava2024impact}. Similar questions have recently been explored within esports, where cultural background has been shown to influence player behaviour, communication, and support for international competitions such as the Olympic Games \cite{ribeiro2023olympics, lee2018crosscultural}. Studies have further suggested that national culture contributes to differences in online behaviour, including toxic communication patterns observed in multiplayer games \cite{kordyaka2022understanding,yang2024toxicity}. Although these studies indicate that culture plays an important role in competitive gaming, relatively little work has quantitatively examined whether regional gameplay styles differ in professional \textit{League of Legends} competition.

Team-composition variables have also received attention: cultural and skill diversity can influence performance in multinational rosters \cite{kotrba2025cultural,lin2023diversity}, while gender-related barriers \cite{kordyaka2023gender,Tang2025Dispelling} and communication patterns \cite{sengun2022proteus,vinot2024voice} further shape individual behaviour and team coordination.

Outside the esports literature, organisational and sports management research has consistently demonstrated that cultural diversity influences communication, coordination, creativity, and overall team performance \cite{stahl2010diversity,bell2007deep}. These findings provide theoretical support for examining demographic characteristics such as nationality composition and professional experience within competitive esports teams, and for linking them to broader cultural frameworks (e.g., individualism--collectivism) frequently applied in cross-cultural sport studies \cite{lee2018crosscultural,heine2015culture}.

Despite the growing literature on esports analytics, relatively few studies integrate demographic characteristics, regional differences, behavioural gameplay metrics, and competitive outcomes within a single analytical framework. Existing research typically focuses on either gameplay analytics or cultural factors independently, leaving an important gap in understanding how team composition and regional ecosystems jointly influence professional playstyles.

\section{Method}
\label{sec:method}

\subsection{Teamfight Detection and Prediction}
\label{ssec:teamfight_det}

\textbf{Detection.} The proposed teamfight detection pipeline formalizes video temporal segmentation and semantic classification through the following formulation:$$S^{(q)} = \{I_t\}_{t=t_s^{(q)}}^{t_e^{(q)}}$$The input gameplay video $\mathcal{V}$ is partitioned into non-overlapping temporal segments $S^{(q)}$ of fixed duration $s = 5 \text{ seconds}$. To preserve local spatiotemporal dynamics while minimizing computational overhead, each segment is uniformly subsampled at $1 \text{ Hz}$, yielding a sequence of $5$ representative frames. A fine-tuned YOLO object detector \cite{jocher2023ultralytics} maps each frame $I_t \in S^{(q)}$ to a set of localized champion bounding boxes for both teams.

Let $\bar{c}_{\text{blue}}^{(q)}$ and $\bar{c}_{\text{red}}^{(q)}$ denote the frame-averaged count of detected active champions for the blue and red teams across $S^{(q)}$, respectively. Grounded in a spatial engagement condition requiring simultaneous participation from multiple opposing champions, the pipeline predicts a binary teamfight indicator $z^{(q)} \in \{0, 1\}$ for each interval according to:   $$z^{(q)} = \begin{cases} 1, & \text{if } \bar{c}_{\text{blue}}^{(q)} \ge \theta_p \land \bar{c}_{\text{red}}^{(q)} \ge \theta_p \\ 0, & \text{otherwise} \end{cases}$$where $\theta_p \ge 3$ represents the minimum per-team participation threshold within the localized interaction region. 

\textbf{Prediction.} To complement match-level state tracking, teamfight outcome prediction is performed using a Long Short-Term Memory (LSTM) network equipped with an attention mechanism to model the localized, fine-grained dynamics of individual engagements. Operating on frame sequences within detected teamfight intervals, the model takes as input feature vectors that encode the spatial configuration of champions—including player positions, team centroids, convex hull formation areas ($Area(\mathcal{H}^t)$), and spatial spread ($S^t$)—alongside team cohesion and active champion counts. By capturing evolving spatial relationships and short-term momentum shifts across frames, the attention-based LSTM processes these spatiotemporal representations to predict one of three fight outcomes: a victory for the blue team, a victory for the red team, or a tie.


\subsection{Dataset Construction}
\label{subsec:dataset}

This study investigates regional differences in professional \textit{League of Legends} gameplay using a match-level dataset constructed from publicly available esports broadcasts and player demographic information. Each observation in the dataset represents a single professional match and combines gameplay-derived metrics, demographic characteristics, and contextual information describing both competing teams.

Professional match videos were collected from publicly available YouTube broadcasts and official league channels covering Tier~1 and Tier~2 competitions, including the League of Legends Champions Korea (LCK), League of Legends Pro League (LPL), League of Legends EMEA Championship (LEC), Campeonato Brasileiro de League of Legends (CBLOL), League of Legends Japan League (LJL), EMEA Masters, and the League of Legends World Championship. These competitions were selected to represent a diverse range of competitive regions and gameplay styles.

Between three and six matches were collected from each regional league (CBLOL 4, LCK 3, LEC 4, LPL 6, LJL 6, EMEA Masters 6), while eleven matches were selected from the World Championship because of its greater diversity of participating teams and regions.

For each match, demographic and contextual information was collected from the League of Legends Esports Wiki~\cite{lolwiki} and official team profiles. Player-level variables include nationality, age, and professional experience, which were subsequently aggregated into team-level measures such as average player age and average years of professional experience. Additional contextual variables include team identity, represented country, league, and season.


Teamfight detections and predictions, as described in Subsection~\ref{ssec:teamfight_det}, were subsequently aggregated to produce match-level behavioural variables, including the total number of detected teamfights, the number of analysed gameplay segments, model-based predictions of team advantage, and the ground-truth match outcome.

The resulting dataset integrates four categories of variables:
\begin{itemize}
\item \textbf{Contextual variables}, including league, season, team identities, and represented countries.
\item \textbf{Demographic variables}, including player nationality, average player age, gender, and average professional experience.
\item \textbf{Gameplay variables}, including the number of detected teamfights and total analysed gameplay segments.
\item \textbf{Outcome variables}, including model-based advantage predictions and the ground-truth match winner.
\end{itemize}

Table~\ref{tab:variables} summarizes all variables included in the final dataset.

\begin{table}[ht]
\centering
\caption{Variables included in the professional \textit{League of Legends} match dataset.}
\label{tab:variables}

\begin{tabular}{p{4.2cm}p{10cm}}
\hline
\textbf{Variable} & \textbf{Description} \\
\hline

teamA & Name of Team A \\
teamA\_country & Country represented by Team A \\
teamB & Name of Team B \\
teamB\_country & Country represented by Team B \\
Season & Competition season or year \\
League & Professional league or tournament \\

A\_nat\_p1--A\_nat\_p5 & Nationality of each player on Team A \\
Gender\_A & Gender of Team A roster \\
A\_avg\_age & Average age of Team A players \\
A\_avg\_exp & Average years Team A players have been in the current roster \\

B\_nat\_p1--B\_nat\_p5 & Nationality of each player on Team B \\
Gender\_B & Gender of Team B roster \\
B\_avg\_age & Average age of Team B players \\
B\_avg\_exp & Average years Team B players have been in the current roster \\

teamfights & Total number of teamfights detected by the behavioural model \\
total\_segments & Total number of analysed 5-second gameplay segments \\
teamA\_win & Number of segments in which the model predicted Team A to be winning \\
teamB\_win & Number of segments in which the model predicted Team B to be winning \\
Won\_the\_game & Ground-truth winner of the match \\
\hline
\end{tabular}
\end{table}

\subsection{Statistical Analysis Details}

The automated analysis pipeline (teamfight detection and prediction), the initial data processing, and the descriptive statistics (Table~\ref{tab:descriptive_statistics}) were produced in Python (version 3.5) using \texttt{pandas}, \texttt{SciPy}, and \texttt{statsmodels}. The inferential statistical analyses reported in this study were carried out in R (version 4.6.0) with the \texttt{tidyverse}, \texttt{rstatix}, and \texttt{broom} packages, which fully reproduce the reported values. Descriptive statistics were first computed for all continuous variables to summarize the characteristics of the dataset across competitive regions. For each gameplay variable, the mean, standard deviation (SD), median, and range were calculated to provide an overview of the central tendency and variability within each region.

To evaluate regional differences in gameplay behaviour, inferential analyses were performed using non-parametric methods, appropriate given the small, unequal group sizes and the non-normal, count-based distributions of the gameplay variables. The Kruskal--Wallis $H$ test was used as the primary test for comparing gameplay variables across the competitive regions \cite{kruskal1952use}.

The Kruskal--Wallis test was applied to compare gameplay variables, including the number of detected teamfights and gameplay segments, across the competitive regions. The null hypothesis for each analysis stated that the distributions of the gameplay variable were identical across all regions, while the alternative hypothesis stated that at least one region differed significantly.

Whenever the Kruskal--Wallis test indicated a statistically significant difference ($p < 0.05$), post-hoc pairwise comparisons were performed using Dunn's test with Bonferroni correction to determine which specific regional pairs differed significantly while controlling the family-wise error rate \cite{dunn1964multiple,bonferroni1936teoria}. This approach reduces the likelihood of Type~I errors that arise from conducting multiple pairwise comparisons.

To quantify the magnitude of statistically significant regional differences, the effect size for each Kruskal--Wallis test was calculated using eta-squared ($\eta_H^2$), which provides an estimate of the proportion of variability attributable to regional differences. Effect sizes were interpreted according to conventional guidelines, where values of approximately 0.01, 0.06, and 0.14 represent small, medium, and large effects, respectively \cite{tomczak2014need}.

Relationships between continuous demographic variables, including average player age and average professional experience, and gameplay characteristics were assessed using Spearman's rank correlation coefficient ($\rho$). Spearman's correlation was selected because it measures monotonic relationships without assuming linearity or normally distributed variables, making it appropriate for the characteristics of the present dataset \cite{spearman1904proof}.

For all statistical analyses, statistical significance was determined using a significance level of $\alpha = 0.05$. Where appropriate, exact test statistics, degrees of freedom, adjusted $p$-values, and effect sizes are reported to facilitate interpretation and reproducibility of the findings.

\section{Results}
\label{sec:results}

The results are presented according to the research questions introduced in Section~\ref{sec:introduction}. First, descriptive statistics provide an overview of the dataset and regional characteristics. This is followed by inferential analyses addressing regional differences in engagement intensity (RQ1), the relationship between match duration and engagement behaviour (RQ2), the influence of demographic variables (RQ3), the consistency of regional playstyles (RQ4), the ability of gameplay behaviour to predict match outcomes (RQ5), and cultural blocs and roster nationality (RQ6). An exploratory analysis of ecosystem maturity closes the section.

\subsection{Game Information Statistics}

Before addressing the research questions, descriptive statistics were computed to characterise the games in the dataset. For each match, we derived:
\begin{itemize}
    \item the total number of detected teamfights;
    \item the total number of 5-second gameplay segments (a proxy for match duration);
    \item engagement intensity, defined as the ratio of teamfights to segments;
    \item the number of segments in which Team~A or Team~B was predicted to be in a winning position;
    \item the final match outcome;
    \item additional covariates capturing team composition, including average player age and average competitive experience.
\end{itemize}

Table~\ref{tab:descriptive_statistics} reports the descriptive statistics for the main variables in the dataset, including means, standard deviations, and distributional properties (minimum, quartiles, and maximum values). These summaries provide an overview of both match-level dynamics and structural characteristics of teams across the sample.

\begin{table}[H]
\centering
\caption{Descriptive statistics of key match and team variables.}
\label{tab:descriptive_statistics}
\begin{tabular}{lrrrrrrr}
\hline
Variable & Mean & Std & Min & 25\% & Median & 75\% & Max \\
\hline
Season & 2024.18 & 2.26 & 2018.0 & 2024.5 & 2025.0 & 2025.0 & 2026.0 \\
A\_avg\_age & 23.17 & 1.55 & 19.0 & 22.4 & 23.1 & 24.2 & 26.4 \\
A\_avg\_exp (years) & 1.58 & 0.86 & 0.29 & 0.95 & 1.43 & 2.1 & 4.7 \\
B\_avg\_age & 23.44 & 1.44 & 21.0 & 22.2 & 23.0 & 24.5 & 26.6 \\
B\_avg\_exp (years) & 1.37 & 1.09 & 0.23 & 0.66 & 1.09 & 1.57 & 4.7 \\
teamfights & 84.05 & 39.77 & 22.0 & 60.0 & 74.5 & 100.75 & 211.0 \\
total segments & 362.35 & 64.63 & 263.0 & 315.75 & 351.0 & 394.0 & 552.0 \\
teamA win segments & 106.6 & 34.16 & 52.0 & 78.75 & 101.0 & 130.5 & 180.0 \\
teamB win segments & 104.32 & 28.74 & 57.0 & 86.75 & 98.5 & 117.25 & 204.0 \\
\hline
\end{tabular}
\end{table}

The descriptive statistics provide a baseline view of how often teams engage in fights, how long games tend to last, and how these patterns vary across regions. The subsequent inferential analyses build on these statistics to address RQ1--RQ6 using the methods described in Section~\ref{sec:method}.

\begin{figure}[htbp]
    \centering
    \includegraphics[width=0.9\linewidth]{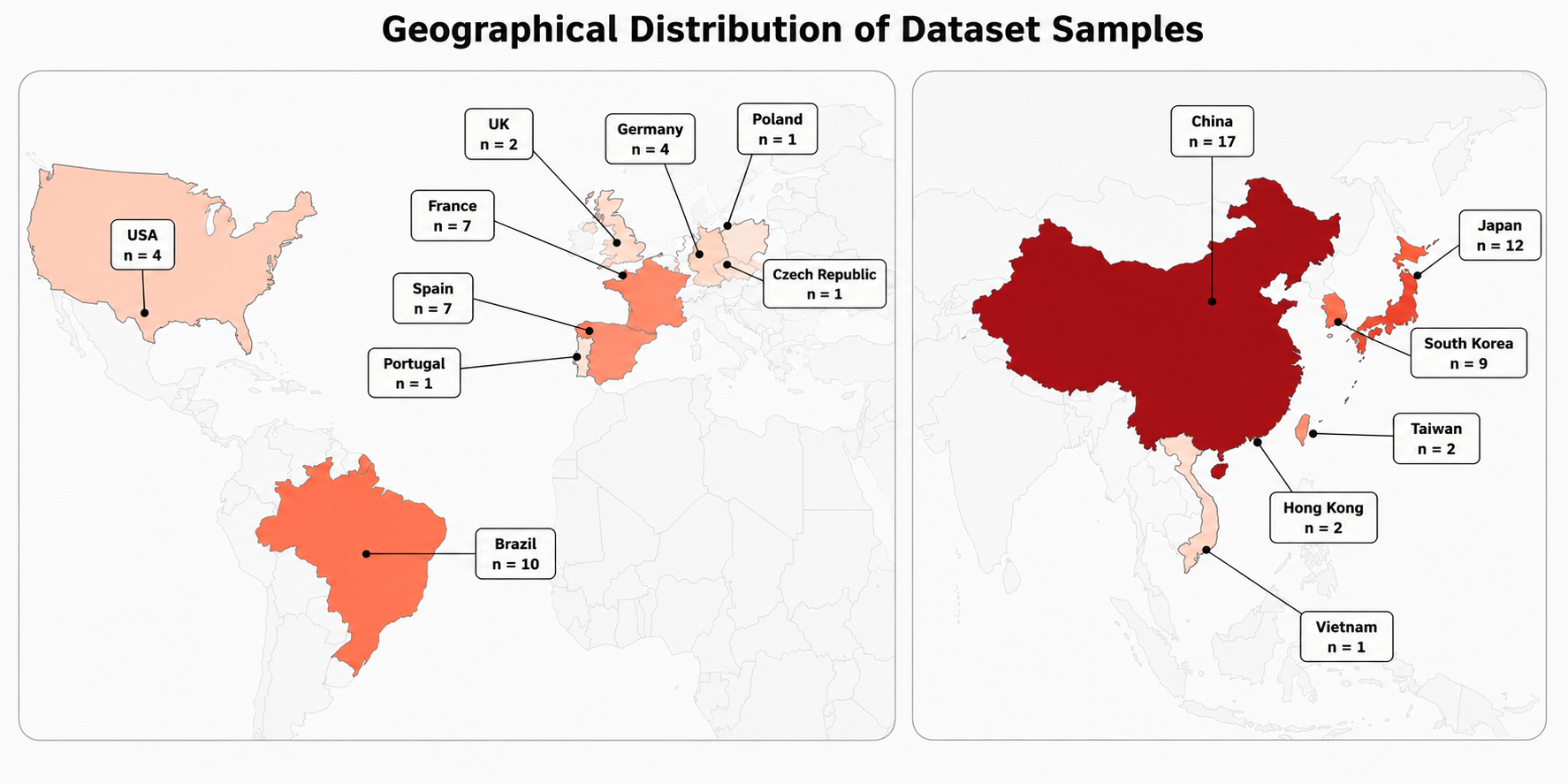}
    \caption{Geographical distribution of dataset samples across countries. Darker regions indicate a larger number of professional match samples included in the dataset.}
    \label{fig:country_samples_world_map}
\end{figure}

\subsection{Descriptive Statistics}

The final dataset consisted of 40 professional \textit{League of Legends} matches collected from seven competitive ecosystems: CBLOL (Brazil, $n=4$), LCK (Korea, $n=3$), LEC (Europe, $n=4$), LPL (China, $n=6$), LJL (Japan, $n=6$), EMEA Masters ($n=6$), and the World Championship ($n=11$). The matches span multiple competitive seasons between 2018 and 2026 and include both regional leagues and international tournaments.

Figure~\ref{fig:country_samples_world_map} illustrates the geographical distribution of the collected matches. The dataset covers professional competitions from Asia, Europe, and South America, together with international tournaments that include teams from multiple competitive regions. This geographical diversity provides an appropriate basis for investigating regional differences in professional gameplay behaviour.

Table~\ref{tab:regional_statistics} summarizes the descriptive statistics—including sample size, mean, standard deviation, median, minimum, and maximum values—for both the total number of detected teamfights and overall gameplay segments across competitive regions. While the teamfight frequency provides an overview of regional gameplay aggression, the total segment count serves as a proxy for overall match duration (with each segment representing five seconds of gameplay), establishing key contextual metrics prior to addressing the research questions.


\begin{table}[htbp]
\centering
\caption{Descriptive statistics of gameplay variables across competitive regions.}
\label{tab:regional_statistics}
\setlength{\tabcolsep}{4.5pt}

\begin{tabular}{lccccccccc}
\hline
& & \multicolumn{4}{c}{Detected teamfights} &
\multicolumn{4}{c}{Gameplay segments} \\
\cline{3-6}\cline{7-10}
League & $n$ & Mean & SD & Median & Range & Mean & SD & Median & Range\\
\hline
CBLOL        & 4  & 86.5  & 7.9  & 88.0  & 76--94  & 409.5 & 29.2 & 396.5 & 392--453\\
LCK          & 3  & 91.0  & 21.0 & 96.0  & 68--109 & 345.7 & 68.4 & 315.0 & 298--424\\
LEC          & 4  & 103.2 & 36.7 & 109.5 & 55--139 & 381.2 & 66.8 & 370.0 & 323--462\\
LPL          & 6  & 93.3  & 41.1 & 89.5  & 34--141 & 421.3 & 94.3 & 420.0 & 300--552\\
LJL          & 6  & 57.2  & 34.1 & 55.0  & 22--113 & 345.2 & 44.3 & 349.5 & 276--397\\
EMEA Masters & 6  & 57.8  & 18.8 & 54.5  & 39--84  & 343.2 & 28.6 & 345.0 & 302--372\\
Worlds       & 11 & 98.2  & 52.7 & 72.0  & 52--211 & 330.5 & 56.7 & 316.0 & 263--469\\
\hline
\end{tabular}

\end{table}

\begin{figure}[H]
    \centering
    \includegraphics[width=0.90\linewidth]{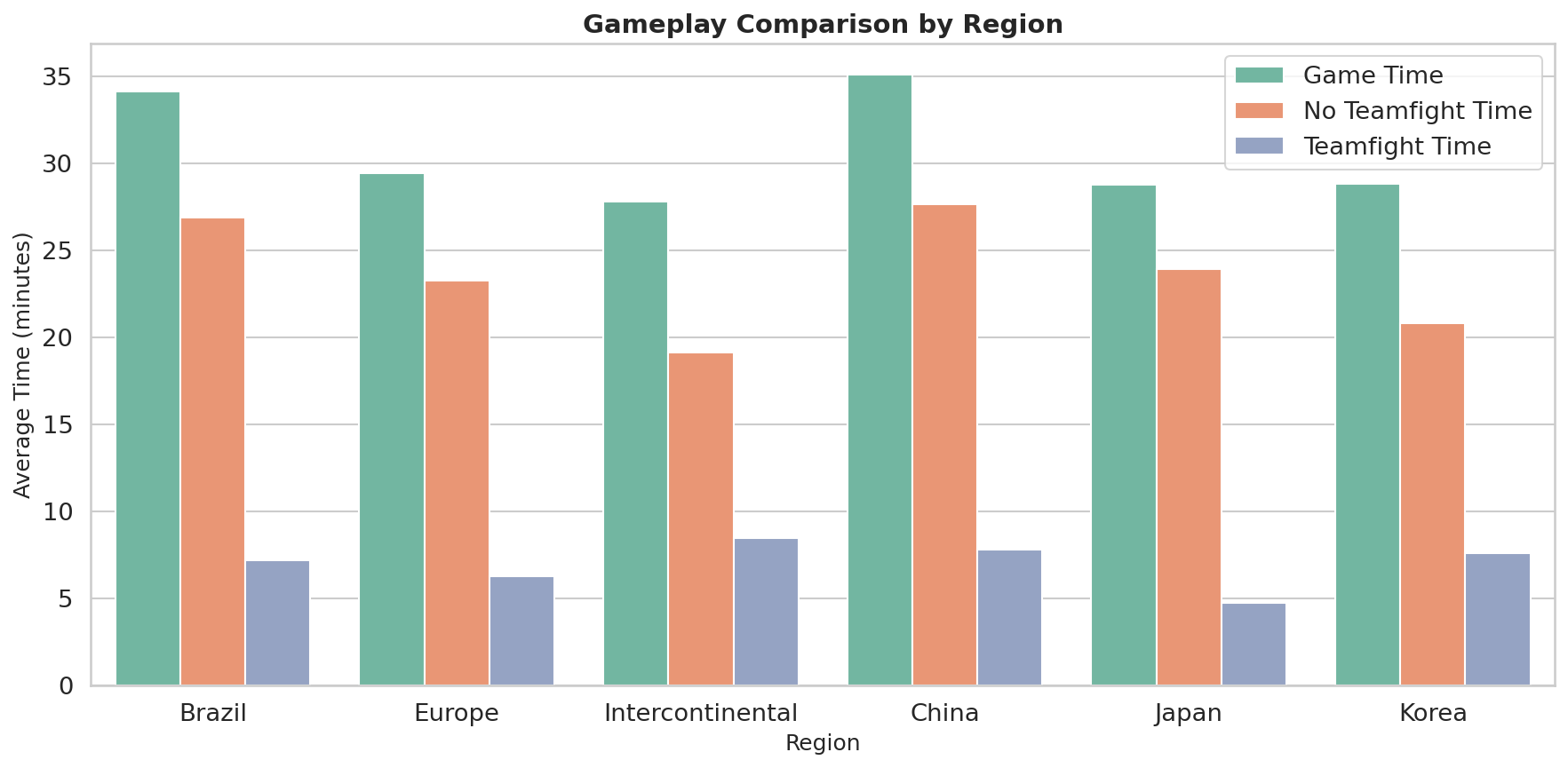}
    \caption{Comparative gameplay metrics by competitive region, including average match duration (minutes), average time spent outside teamfights (minutes), and average time spent in teamfights (minutes).}
    \label{fig:regional_gameplay_comparison}
\end{figure}

To compare gameplay structure across regions, Figure~\ref{fig:regional_gameplay_comparison} decomposes the average match into time spent in teamfights and time spent outside them (in minutes).

Overall, the combined descriptive results indicate clear regional variation in gameplay structure and engagement patterns. However, these differences remain descriptive and require inferential statistical testing before drawing formal conclusions.

\subsection{RQ1 --- Regional Differences in Engagement Intensity}

RQ1 asked whether engagement intensity differs across professional competitive regions. Engagement intensity was operationalized as the ratio between detected teamfights and total gameplay segments, thereby controlling for differences in overall match duration.

A Kruskal--Wallis $H$ test (non-parametric, consistent with the Method section) found \textbf{no} significant effect of region on engagement intensity, $H(6) = 7.89$, $p = 0.246$, $\eta_H^2 = 0.057$ (small-to-medium). Because the omnibus test was non-significant, no post-hoc pairwise comparisons were performed.

Overall, the leagues rank in an intuitive descriptive order, but the differences are \textbf{not statistically resolvable} at this sample size ($n=40$): the answer to RQ1 is \textbf{not resolvable} here, and the ordering should be reported as exploratory.

\subsection{RQ2 --- Match Duration and Engagement Behaviour}

RQ2 asked whether longer matches are associated with lower engagement intensity. The underlying assumption was that extended games involve slower pacing, increased macro-oriented play, and fewer direct engagements relative to total game duration.

The descriptive findings, however, produced mixed evidence. As Figure~\ref{fig:regional_gameplay_comparison} shows, Chinese (LPL) competitions had among the longest matches, yet these longer games did not correspond to lower engagement intensity; many long-duration LPL matches maintained moderate or high levels of sustained aggression throughout the game.

For example, LPL matches were the longest in the sample (mean 421 segments, about 35 minutes) yet showed only intermediate engagement intensity (0.213), whereas Worlds matches were the shortest (mean 330 segments, about 28 minutes) and the most engagement-intensive (0.304).

These observations suggest that longer games do not inherently reduce engagement behaviour. Instead, extended matches may create additional opportunities for repeated skirmishes, objective contests, and late-game teamfights. Professional matches with strong competitive balance may naturally generate prolonged gameplay alongside continued engagement frequency.

The relationship between match duration and aggression therefore appears more complex than initially expected. Rather than being negatively correlated, duration and engagement may interact differently depending on regional strategic identity. Some regions appear to maintain high aggression regardless of match length, whereas others adopt more selective engagement strategies even during shorter matches.

The global Spearman correlation between duration and engagement intensity was weak and \textbf{non-significant} ($\rho = -0.12$, $p = 0.449$), and within-league coefficients flipped sign (LPL $\rho = +0.60$, Worlds $\rho = -0.33$). The answer to RQ2 is \textbf{negative}: duration and engagement are essentially independent.

\subsection{RQ3 --- Demographics and Playstyle}

RQ3 asked whether demographic characteristics are associated with gameplay behaviour. Specifically, younger and less experienced rosters were expected to exhibit higher engagement intensity and more aggressive playstyles, whereas older and more experienced teams were expected to display more controlled gameplay.

The dataset included player age and estimated professional experience for all participants, enabling descriptive comparisons across regions. Emerging and academy-level competitions generally contained younger rosters with lower average professional experience. For example, several LJL and EMEA Masters teams featured players with less than one year of competitive experience on average. In contrast, established LCK and Worlds rosters often included players with longer roster tenure (this field measures years on the \emph{current} roster, not career length; its maximum in the data is 4.7 years).

Despite these demographic differences, no direct statistically significant relationship was identified between average team age or experience and engagement intensity (team-level Spearman: age $\rho=-0.11$, roster tenure $\rho=-0.04$, homogeneity $\rho=+0.06$; all $p>0.3$).

Overall, RQ3 is answered in the negative: neither team age, roster tenure, nor nationality homogeneity shows a measurable association with engagement intensity.

\begin{figure}[htbp]
    \centering
    \includegraphics[width=0.8\textwidth]{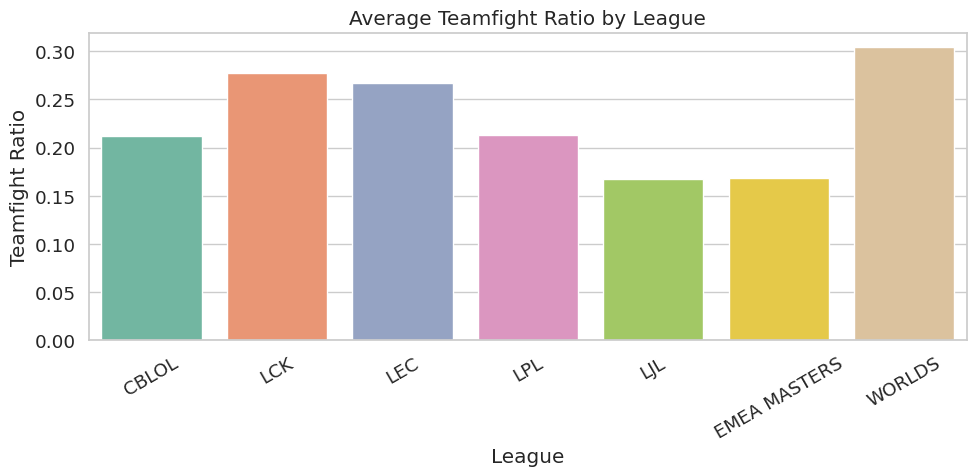}
    \caption{Average teamfight ratio across different League of Legends professional leagues and international tournaments. The figure compares the proportion of teamfights observed in each competition, highlighting differences in gameplay tendencies.}
    \label{fig:teamfight_ratio_by_league}
\end{figure}

\subsection{RQ4 --- Consistency of Playstyles Across Regions}

RQ4 asked whether some regions exhibit more consistent gameplay identities than others. Specifically, it was expected that established major regions such as LCK would demonstrate lower variability in engagement behaviour, while emerging regions such as LJL and CBLOL would display greater inconsistency.

A Fligner--Killeen test of homogeneity of variances across leagues was \textbf{not} significant ($\chi^2(6) = 7.34$, $p = 0.29$), so the findings do \textbf{not} support this hypothesis.

Overall, there is \textbf{no statistical evidence} that playstyle consistency differs across ecosystems; the descriptive CV pattern only partially matches the expectation in RQ4 (LJL most variable, but CBLOL---not LCK---most consistent).

\subsection{RQ5 --- Predicting Match Outcome from Behaviour}

RQ5 asked whether gameplay behaviour can help predict match outcomes. In particular, it was expected that higher engagement intensity and stronger teamfight performance would be associated with increased probability of victory.

Because \texttt{teamfights} is a single match-level count shared by both teams, a per-team ``teamfight advantage'' does not exist; the valid predictor is the model's game-state advantage \texttt{adv\_diff}\,$=$\,\texttt{teamA\_win}\,$-$\, \texttt{teamB\_win}. Using it, the favoured team won 25 of 40 matches (62.5\%), above chance but only marginally (one-sided binomial $p = 0.077$).

To model this relationship more formally, a logistic regression was fitted with the model-estimated game-state advantage as the predictor of match outcome:

\begin{equation}
P(\text{win}) = \frac{1}{1 + e^{-(\beta_0 + \beta_1 \texttt{$adv\_diff$})}}
\end{equation}

where the predictor is the game-state advantage \texttt{adv\_diff}, not a per-team teamfight difference. The coefficient had the expected positive sign but was \textbf{not} significant (odds ratio $= 1.012$ per segment, 95\% CI $[0.998, 1.029]$, $p = 0.112$; McFadden $R^2 = 0.048$; in-sample AUC $= 0.667$).




Overall, the model's advantage predicts the winner \textbf{above chance but only weakly, at trend level} (62.5\%, AUC $0.667$); the answer to RQ5 is directional only and indicates a trend that should be further evaluated with more samples.

\subsection{RQ6 --- Cultural Blocs and Roster Nationality}

RQ6 asked whether engagement intensity is associated with broader cultural blocs or with roster nationality composition. Grouping the leagues into an Eastern bloc (LCK, LPL, LJL), a Western bloc (LEC, CBLOL, EMEA Masters) and an international category (Worlds), a Kruskal--Wallis test found no difference in engagement intensity across blocs ($H(2) = 1.74$, $p = 0.420$). The East and West blocs had almost identical mean engagement intensity (0.208 versus 0.209; Hodges--Lehmann difference $-0.002$, 95\% CI $[-0.071, 0.063]$); the corresponding pairwise contrast, reported here descriptively because the omnibus test was not significant, was null (Dunn $p = 1.00$). Roster nationality homogeneity---the share of a team's five players sharing the most common nationality---was likewise unrelated to engagement (team-level Spearman $\rho = +0.06$, $p = 0.584$), although it tracked region as expected (fully homogeneous LCK rosters versus multinational LEC and EMEA rosters). The answer to RQ6 is therefore negative: no East--West cultural signal or nationality-composition effect is detectable in these data.

\subsection{Exploratory Analysis: Ecosystem Maturity}

\begin{figure}[htbp]
    \centering
    \includegraphics[width=0.75\linewidth]{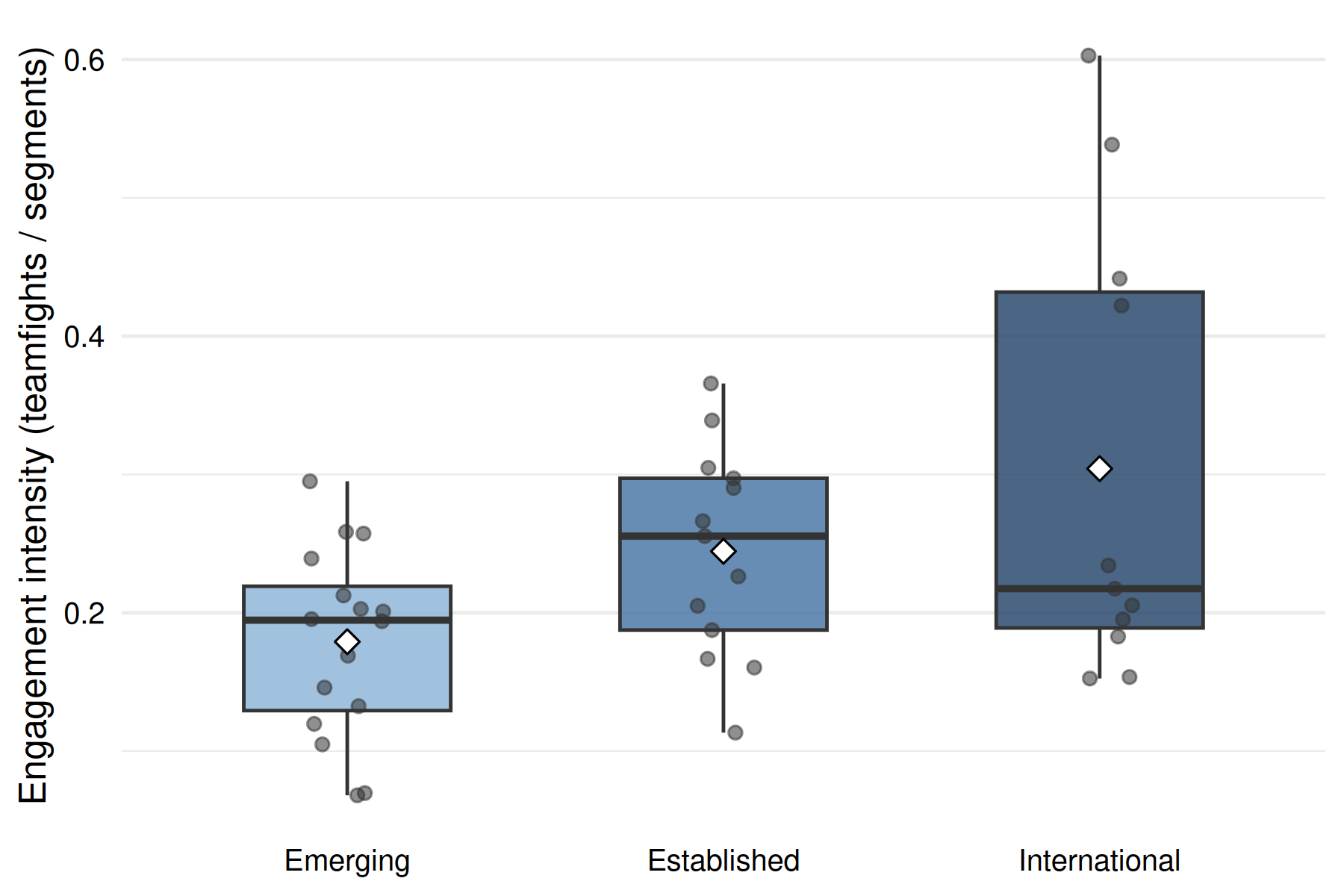}
    \caption{Engagement intensity by ecosystem-maturity tier. Boxes show the median and interquartile range, grey points individual matches, and white diamonds the tier mean. Mean engagement intensity rises across tiers (emerging $0.179$, established $0.244$, international $0.304$; Kruskal--Wallis $p = 0.059$, $n = 40$).}
    \label{fig:maturity}
\end{figure}

Because none of the pre-specified questions produced a significant regional effect, we additionally examined a theory-driven grouping into three ecosystem-maturity tiers: emerging (LJL, CBLOL, EMEA Masters), established (LCK, LPL, LEC) and international (Worlds). Engagement intensity increased monotonically across the tiers (Figure~\ref{fig:maturity}; emerging $0.179$ $<$ established $0.244$ $<$ international $0.304$), a difference that reached trend-level significance (Kruskal--Wallis $p = 0.059$); raw teamfight counts showed the same ordering ($p = 0.071$). This maturity gradient is the clearest structure in the data and is advanced as an exploratory finding rather than a confirmed effect.

\section{Discussion}

\subsection{Principal findings}
While non-parametric testing across the 40-match sample showed that regional variances did not cross standard statistical significance thresholds, the empirical trends revealed intuitive alignments in engagement intensity across leagues. Furthermore, behavioural features demonstrated a modest ability to predict match winners, achieving performance slightly above chance level. Consequently, this work serves as a foundational, exploratory blueprint of professional playstyles, offering an initial framework for understanding regional tactical nuances and guiding future confirmatory research.

\subsection{Established versus emerging ecosystems}
The clearest structure emerged when the seven leagues were collapsed into three ecosystem-maturity tiers, where mean engagement intensity rose monotonically from emerging to established to international play (Figure~\ref{fig:maturity}; trend level, $p\approx0.06$). This is consistent with the idea that more mature, higher-stakes competition converges on a more engagement-heavy style. The gradient concerns the \emph{average} level of engagement rather than its variability: within-league consistency did not differ significantly across ecosystems (RQ4), and one emerging league (CBLOL) was in fact descriptively the most consistent of all. A caveat is that the international tier may rank highest because the World Championship concentrates the strongest teams under high-stakes conditions, rather than through ecosystem maturity as such---a distinction the present design cannot resolve. We nonetheless advance the gradient as the study's central exploratory pattern and the most promising target for confirmatory work with a larger sample.

\subsection{Absence of an East--West divide}
Contrary to the individualism--collectivism framing common in cross-cultural sport research \cite{lee2018crosscultural,lee2012differences}, we found no measurable East--West difference in engagement behaviour (Dunn $p=1.00$), and roster nationality homogeneity was likewise unrelated to engagement (RQ6). Whatever cultural variation exists between, for example, Korean and European professional play is not expressed through teamfight frequency at this scale. This null result is itself informative and cautions against reading strong cultural narratives into aggregate gameplay counts.

\subsection{Practical implications}
For practitioners, the pipeline offers a low-cost way to quantify a team's or an opponent's engagement tendencies directly from broadcast video, without proprietary telemetry. Engagement pacing emerges as a scouting axis worth tracking, though the trend-level evidence means such use should for now remain descriptive.

\subsection{Limitations}
Several limitations constrain interpretation. The sample is small and unequal ($n=40$; some leagues have as few as three matches), which limits statistical power and is the most likely reason the descriptive orderings do not reach significance. League and competitive season/meta are partially confounded (for example, all sampled LPL matches are from 2023 and LCK and CBLOL from 2026), so regional style cannot be separated from the patch of that year. Matches were sampled from publicly available broadcasts, and the accuracy of the teamfight-detection and game-state models was not formally validated here. Finally, engagement intensity is a match-level metric shared by both teams, which limits team-level behavioural inference.

\subsection{Future work}
The most direct improvement is more data: expanding to roughly 20--30 matches per region would likely resolve the maturity gradient and enable adequately powered regional and cultural comparisons. Formal validation of the detection and game-state models against annotated ground truth would strengthen the pipeline as a measurement instrument, and richer behavioural features such as objective timing and spatial dispersion could capture strategic dimensions beyond teamfight frequency.

\section{Conclusion}
This study analysed 40 professional \textit{League of Legends} matches from seven competitive ecosystems using an automated video-analysis pipeline that detects teamfights and estimates the evolving game state. Across six research questions, none produced a statistically supported answer at this sample size: regional differences in engagement were visible descriptively but not resolvable, no East--West cultural divide appeared, team demographics were unrelated to playstyle, and behaviour predicted winners only weakly. The one coherent pattern was a trend-level rise in engagement with ecosystem maturity. The study's contributions are therefore an automated, reusable pipeline for behavioural esports analysis and a first exploratory mapping of regional playstyles, which together motivate a larger, adequately powered study before firm cultural conclusions are drawn.





\bibliographystyle{ieeetr}
\bibliography{sample}

\end{document}